# Zero-field capacitance spectroscopy of giant valley splitting in silicon quantum wells

Jinichiro Noborisaka*, Hiroshi Irie, Toshiaki Hayashi, and Gento Yamahata

*Basic Research Laboratories, NTT, Inc.*

*3-1 Morinosato-Wakamiya, Atsugi, Kanagawa 243-0198 Japan*

**E-mail: jinichiro.noborisaka@ntt.com*

Valley splitting is a key energy scale in silicon spin qubits. Giant valley splitting in silicon-on-insulator (SOI) quantum wells fabricated by separation by implanted oxygen (SIMOX) has previously been identified through electrical transport measurements. Unlike electrical conductivity, quantum capacitance is directly related to the thermodynamic density of states, providing a quantitative signature of valley occupation that is not directly dependent on carrier mobility. Here, we investigate the applicability of capacitance spectroscopy to the quantitative evaluation of giant valley splitting at zero magnetic field. Magnetocapacitance measurements at 14 T revealed Landau-level filling sequences consistent with valley polarization. Guided by these results, a model-based analysis of the zero-field capacitance yielded a quantum-capacitance plateau ratio of approximately two, consistent with the onset of occupation of the upper valley branch. The valley splitting estimated from the zero-field capacitance features reached approximately 35 meV, consistent with previous transport studies. These results highlight the potential of zero-field capacitance spectroscopy as a quantitative thermodynamic probe of valley splitting without the need for repeated high-field measurements.

A sufficiently large valley splitting is important for silicon spin qubits based on quantum dots because the valley degree of freedom affects electron-spin coherence and quantum gate fidelity[1–4]. Its origin and control have been studied in quantum dots [2] and silicon quantum wells[5–7]. In a (001) Si quantum well, quantum confinement and valley-dependent effective masses separate the sixfold-degenerate conduction-band valleys of bulk Si into the twofold-degenerate $\Delta_2$ group and the fourfold-degenerate $\Delta_4$ group. The $\Delta_2$ valleys have a larger confinement mass and thus lower confinement energy, placing them below the $\Delta_4$ valleys under typical conditions.[8,9] Intervalley coupling induced by the interface potential of the Si quantum well further lifts the twofold degeneracy of the $\Delta_2$ valleys, yielding two valley states at different energies.[8,10,11] This energy difference is called the valley splitting. In conventional $Si/SiO_2$ systems, valley splitting typically ranges from several hundred μeV to a few meV and increases linearly with the electric field perpendicular to the $Si/SiO_2$ interface.[2,5,7,12-14] When the splitting is sufficiently large for the upper valley state to remain unoccupied, the electron system is valley polarized.

Giant valley splitting at zero magnetic field has been reported in silicon-on-insulator (SOI) structures fabricated by separation by implanted oxygen (SIMOX), in which the buried oxide (BOX) is formed by oxygen ion implantation. Previous studies of SIMOX SOI structures have examined how the $Si/SiO_2$ interface and electron confinement affect valley splitting.[15–19] The structure contains distinct $Si/SiO_2$ interfaces at the thermally grown front-gate oxide (FOX) and the BOX. For electrons localized near the FOX interface, valley splitting ranges from a few hundred μeV to a few meV, as in conventional $Si/SiO_2$ systems. In contrast, valley splitting reaches several tens of meV for electrons localized near the BOX interface.[15,16] Such large valley splitting was identified from the fractions of electrons occupying each valley, inferred from Shubnikov–de Haas (SdH) oscillations in a magnetic field, and their gate-voltage dependence.[15] Zero-field conductance also exhibits a feature attributed to the transition into the valley-polarized state, allowing its boundary to be estimated without an applied field.[16] However, zero-field conductance alone provides limited evidence for this assignment, and magnetic-field measurements have been used for confirmation. This motivates a zero-field probe of valley polarization.

Capacitance measurements reflect the charge susceptibility of the electronic system[20,21] and have been widely used to probe the density of states in two-dimensional electron systems. Applications include observing Landau quantization in Si (001) inversion layers[22], determining spin and valley gaps[23], extracting the g-factor in two-dimensional systems[24], and measuring the quantum capacitance of an individual carbon nanotube[25].

Here, we performed capacitance measurements on a SIMOX SOI quantum well to evaluate valley polarization at zero magnetic field. The thermodynamic density of states is expected to change between the fully and partially valley-polarized regimes as the number of occupied valley branches changes. We tested consistency with valley polarization by comparing the extracted quantum capacitance with the theoretical prediction for the device.

The gate capacitance $C_{FG,}$ measured as a function of the front-gate voltage, is modeled as a series combination of the geometric capacitance $C_G$ and the quantum capacitance $C_Q$ of the well[21]:

$$C_{FG} = \left(C_G^{-1} + C_Q^{-1}\right)^{-1}. \tag{1}$$

$C_G$ depends mainly on the device geometry, whereas $C_Q$ is related to the thermodynamic density of states $D = dn_s/d\mu$ of the two-dimensional system by[20,21]

$$C_Q = e^2LWD, \tag{2}$$

where e is the elementary charge, $n_s$ is the two-dimensional electron density, $\mu$ is the chemical potential, and L and W are the gate length and width, respectively. Within the effective-mass approximation, the density of states of an ideal two-dimensional electron system in Si is $D = g_sg_vm_t/(2\pi\hbar^2)$, where $g_s$ and $g_v$ are the spin and valley degeneracies, respectively, $m_t$ is the in-plane effective mass, and $\hbar$ is the reduced Planck constant. Thus, changes in valley degeneracy can be evaluated by extracting the quantum capacitance from the measured gate capacitance after accounting for the geometric contribution.

The device was fabricated on a SIMOX substrate annealed at 1350 °C for 40 h. Fabrication is described in Ref. 26. Figure 1 shows the device structure. The SOI layer, front-gate oxide (FOX), and buried oxide (BOX) have thicknesses of $t_{SOI}$ = 6 nm, $t_{FOX}$ = 20 nm, and $t_{BOX}$ = 400 nm, respectively. The gate length and width are L = 400 μm and W = 200 μm, giving a nominal area of $A = LW = 8.0 \times 10^{-8}$ $m^2$. The front gate (FG) and back gate (BG) control the electron density and distribution across the Si layer. Measurements were performed at 4.2 K and at magnetic fields of 0 and 14 T. At each $V_{BG}$, the capacitance $C_{FG}$ between the front gate and the electron channel was measured as a function of $V_{FG}$ using an Andeen–Hagerling 2700A capacitance bridge, with a 30 mV rms excitation at 600 Hz. The measured loss remained near zero, as at lower frequencies, suggesting adequate electronic response at 600 Hz.

We first measured magnetocapacitance at T = 4.2 K in a perpendicular field of B = 14 T (Fig. 2). The map combines traces of $C_{FG}$ versus $V_{FG}$ at each $V_{BG}$. The negative and positive $V_{BG}$ regions show distinct patterns. At $V_{BG} < 0$, the dips are widely spaced in $V_{FG}$, with faint fine structure at low $V_{FG}$. Here, electrons are expected to lie predominantly near the FOX interface, with small valley splitting of several hundred μeV to a few meV as at conventional $Si/SiO_2$ interfaces. In contrast, for $V_{BG} > 0$, splitting features emerge in the negative $V_{FG}$ region, as indicated by dotted lines. At $V_{BG}$ = 60 V, electron accumulation begins near $V_{FG}$ = -3.0 V, and an additional feature with a distinct slope appears near $V_{FG}$ = -1.3 V. Fine structure is also resolved within these splitting features. Under positive back-gate bias, the electron wave function is pushed toward the BOX interface, where giant valley splitting is expected.[15,16]

A perpendicular magnetic field quantizes two-dimensional electron states into Landau levels. The cyclotron gap is $\Delta E_c = \hbar \omega_c$. A Landau level with spin and valley degeneracies $g_s$ and $g_v$ contains $n_{LL} = g_s g_v eB/h$ states per unit area. The magnetic field also produces a Zeeman splitting of $\Delta E_Z = g_e \mu_B B$ , where $g_e$ is the electron g factor and $\mu_B$ is the Bohr magneton. At B = 14 T, the cyclotron and Zeeman energies are approximately 8.5 and 1.6 meV, respectively, taking $g_e = 2.0$. When both degeneracies are lifted, each resolved Landau level has eB/h states per unit area, corresponding to $3.4 \times 10^{15}$ $m^{-2}$. For simplicity, we use the classical geometric capacitance to estimate the electron density as $n_C = C_G|V_{FG}-V_{th}|/(eLW)$, where $V_{th}$ is the front-gate threshold for electron accumulation at each $V_{BG}$. For $V_{BG} > 0$, we assume electrons near the BOX interface, so the finite SOI thickness reduces the capacitance to $C_G = \varepsilon_0 \varepsilon_{SiO_2} LW/(t_{FOX} + t_{SOI}\, \varepsilon_{SiO_2}/\varepsilon_{Si})$.

This capacitance and the density per resolved Landau level give a front-gate voltage interval of 0.34 V for a unit change in filling factor ($\Delta\nu = 1$). At $V_{BG} < 0$, the geometric capacitance is $C_G = LW\, \varepsilon_0 \varepsilon_{SiO_2}/t_{FOX}$, giving $\Delta V_{FG}$ = 0.315 V. Here, pronounced features appear at intervals of approximately 1.26 V. This interval is four times $\Delta V_{FG}$, consistent with near-degenerate spin and valley states and the opening of a cyclotron gap every four filling factors. At $V_{BG} > 0$, finer structure appears between the two branches of the split feature. Its spacing of approximately 0.34 V agrees with that for $\Delta\nu = 1$ at positive $V_{BG}$ and is consistent with lifted spin and valley degeneracies. Particularly deep dips appear at $\nu$ = 2, 4, and 6, as marked by red arrows. These filling factors were assigned from quantum Hall resistance. The even-filling dips are consistent with lifted valley degeneracy and a cyclotron gap larger than the Zeeman splitting, as illustrated on the right of Fig. 2. Together, features at unit filling intervals and deeper dips at even fillings support valley polarization, as found previously in SIMOX MOSFETs. At higher $V_{FG}$, the features indicated by the green arrows suggest the onset of occupation of the upper valley branch and its Zeeman splitting.[27]

The $\nu = 1$ feature is difficult to resolve, although a faint signature is visible near $V_{BG}$ = 10 V as indicated by the black arrow. At this low electron density, BOX-interface roughness and related effects may limit channel conduction and suppress carrier supply for the bridge measurement.[28] At $V_{BG} < 0$, fine structure persists up to $\nu = 4$ and weakens thereafter. Zeeman splitting and the small valley splitting typical of $Si/SiO_2$ interfaces may both contribute here. As $V_{FG}$ increases, the electron wave function is pushed closer to the FOX interface, where stronger interface scattering may broaden the Landau levels.[29]

We next measured the zero-field capacitance at $V_{BG}$ = -60, 60, and 100 V [Fig. 3(a)]. The capacitance exhibits distinctly different behavior after the onset of electron accumulation depending on the polarity of $V_{BG}$. At $V_{BG}$ = -60 V, with electrons confined near the FOX interface, the capacitance rises sharply near $V_{FG}$ = -1.5 V and remains nearly constant thereafter. In contrast, at $V_{BG}$ = 60 and 100 V, where electrons initially accumulate near the BOX interface, the sharp rise occurs near $V_{FG}$ = -3.1 and -5.2 V, respectively, followed by a gradual increase as $V_{FG}$ varies. Above $V_{FG}$ = 0.5 V, the capacitance approaches the value measured at -60 V, close to $C_{GF} = \varepsilon_{SiO_2} \varepsilon_0 LW/t_{FOX}$, indicating the onset of electron accumulation at the FOX interface. For the following analysis, we subtract pre-accumulation residual capacitance as a constant offset $C_p$ at each back-gate bias:

$$C_{FG} = C_{exp} - C_p, \tag{3}$$

where $C_{exp}$ and $C_{FG}$ denote the measured and offset-corrected capacitances, respectively.

Figure 3(b) shows expanded traces of $C_{FG}$ at $V_{BG}$ = 60 and 100 V. Both traces exhibit step-like features that may arise from valley splitting. To examine whether these features can be accounted for by a step-like change in quantum capacitance, we model the measured capacitance as

$$C_{\text{model}} = \left(C_{GM}^{-1} + C_{QM}^{-1}\right)^{-1}, \tag{4}$$

where $C_{GM}$ and $C_{QM}$ are phenomenological models for the geometric and quantum capacitances, respectively. The geometric-capacitance model, $C_{GM} = C_G + aV_{FG} + bV_{FG}^2$, accounts for electron redistribution within the well as $V_{FG}$ varies. This quadratic form well approximates the background capacitance from numerical Schrödinger–Poisson (SP) calculations over the same voltage range. To describe a possible step-like change in quantum capacitance, we employ the following sigmoid function:

$$C_{QM}(V) = C_{Q1}\left[1 + \frac{R-1}{1+\exp[-(V_{FG}-V_b)/\omega]}\right]. \tag{5}$$

Here, $C_{Q1}$ is the lower plateau quantum capacitance, R is the upper to lower plateau ratio, $V_b$ is the midpoint voltage, and $\omega$ sets the transition width. Guided by magnetocapacitance, we assumed valley polarization on the first plateau and fixed $C_{Q1}$ at the theoretical value of 10.17 nF ($= e^2LWm_t/\pi\hbar^2$). The remaining parameters, including R, were freely optimized by least-squares fitting of $C_{\text{model}}$ to $C_{FG}$. The fitting ranges were $-2.2 < V_{FG} < -0.75$ V for $V_{BG} = 60$ V and $-3.7 < V_{FG} < -1.3$ V for $V_{BG} = 100$ V. These fitting ranges exclude the peaked onset of the step-like structure. The peak could reflect enhanced electronic compressibility due to electron–electron interactions in the low-density regime.[30-32] As shown in Fig. 3(b), the model reproduces both traces, including steps superimposed on the gradually increasing background. Fits using a quadratic or cubic background without the sigmoid contribution yielded larger fitting errors. These results support the presence of a step-like change in quantum capacitance.

To deduce the $V_{FG}$ dependence of the quantum capacitance, we calculated $C_{Qext}$ from the measured $C_{FG}$ using the fitted $C_{GM}$ above and Eq. (1), without fitting $C_{Qext}$ itself to a sigmoid. Figure 3(c) shows the results. Clear steps with extended plateaus occur at both $V_{BG} = 60$ and 100 V. Notably, the quantum capacitance increases in two nearly equal steps of approximately 10 nF each. Although the lower plateau was fixed at the theoretical value for a spin-degenerate single valley, the upper-to-lower plateau ratio was fitted freely. The nearly twofold increase in quantum capacitance is consistent with the change in the density of states expected at the onset of occupation of the upper valley branch. At $V_{BG} = 60$ V (100 V), the extracted quantum capacitance suggests a valley-polarized state over $-3.0 < V_{FG} < -1.3$ V ($-5.2 < V_{FG} < -2.4$ V) and occupation of both branches above $V_{FG} = -1.3$ V ($-2.4$ V). At $V_{BG} = 60$ V, these boundaries agree closely with magnetocapacitance features in Fig. 2. These results quantitatively support the interpretation of the zero-field capacitance features in terms of valley polarization.

Figure 4(a) maps the second derivative of $C_{exp}$ with respect to $V_{FG}$ at positive $V_{BG}$. Figure 4(b) shows $C_{exp}$ and its first and second derivatives with respect to $V_{FG}$ at $V_{BG} = 60$ V. Two distinct features, A and B, appear at $V_{FG} < 0$ in the map. They reflect the steps in $C_Q$ in Fig. 3(c) and agree well with the positions of the split feature in Fig. 2, consistent with valley polarization between A and B. Their separation increases with $V_{BG}$.

Figure 4(c) shows the valley splitting extracted from these capacitance features. We assign A to the MOSFET threshold, where occupation of the lower (bonding) valley state begins, and B to the onset of the upper (antibonding) valley occupation. Assuming that electrons lie near the BOX interface, we estimate the splitting using the geometric capacitance per unit area $C_{GB} = \varepsilon_{SiO_2}\varepsilon_0/[t_{FOX} + t_{SOI}(\varepsilon_{SiO_2}/\varepsilon_{Si})] \approx 1.57 \times 10^{-3}$ F $m^{-2}$ and the thermodynamic density of states of a spin-degenerate valley branch. The extracted splitting increases approximately linearly with $V_{BG}$ and reaches about 35 meV at $V_{BG} = 100$ V. This is consistent with previous electrical transport results[15,16] and agrees well with optically measured valley splitting[33]. The similar magnitudes and approximately linear bias dependence in capacitance and transport support assignment to giant valley splitting in SIMOX. We performed self-consistent SP calculations to test whether B could arise from a different orbital excited state. We used confinement masses of $0.916m_0$ and $0.19m_0$ for the $\Delta_2$ and $\Delta_4$ valleys, respectively, a $Si/SiO_2$ barrier height of 3.1 eV, and an oxide effective mass of $0.5m_0$. The calculations omitted strain and valley mixing. At both $V_{BG} = 60$ and 100 V, the first orbital excited state belongs to the fourfold-degenerate $\Delta_4$ group. Its calculated energy exceeds the Fermi level by about 35 and 41 meV, respectively, making the onset of occupation of this orbital state an unlikely explanation for feature B.

Magnetocapacitance showed pronounced features at even filling factors ($\nu = 2, 4, 6$) in the valley-polarized region, where giant valley splitting occurs, and at $\nu = 4, 8, 12$ in the nearly valley-degenerate region. In the valley-polarized region, Zeeman splitting produces spin structure within the cyclotron interval. In the nearly valley-degenerate region, the small valley splitting typical of $Si/SiO_2$ interfaces and the Zeeman splitting produce finer structure within the dominant fourfold filling sequence. These observations are consistent with the lifting of spin and valley degeneracies by the strong magnetic field and the giant valley splitting at the SIMOX BOX interface. The zero-field quantum capacitance is also consistent with the theoretical prediction for valley polarization. The extraction depends on the geometric-capacitance model, limiting unique identification of valley polarization from zero-field capacitance alone. Nevertheless, the capacitance measurements provide quantitative support for the interpretation of features previously observed in zero-field transport.

We are deeply grateful to Kei Takashina for the valuable information and helpful discussions. We also thank Katsuko Nishiguchi for his advice on device fabrication.

# Figure captions

Fig. 1. Device structure, measurement configuration, and valley states in the SIMOX quantum well. Confinement along [001] separates the six bulk Si valleys into the lower $\Delta_2$ and upper $\Delta_4$ valley groups. Interface-induced coupling further splits the $\Delta_2$-derived states into lower $|+\rangle$ and upper $|-\rangle$ states separated by $\Delta_{VS}$; spin degeneracy is omitted from the level diagram. The adjacent schematic shows their densities of states and populations $n_+$ and $n_-$ at chemical potential $\mu$. The capacitance bridge (C.B.) measures capacitance between the front gate and shorted source/drain.

Fig. 2. Magnetocapacitance spectroscopy at $T = 4.2$ K and $B = 14$ T applied perpendicular to the Si (001) plane. Left: measured $C_{exp}$ as a function of $V_{FG}$ and $V_{BG}$. Dotted lines bound the valley-polarized region for $V_{BG} > 0$. The oscillations are interpreted in terms of Landau-level filling: prominent FOX-side minima correspond to fourfold filling increments, and finer BOX-side structures to resolved spin and valley states (red arrows). The $\nu = 1$ feature and the Zeeman splitting of the upper valley branch are indicated by the black and green arrows, respectively. Right: schematic density of states and corresponding capacitance response for a valley-polarized system with Zeeman-resolved Landau levels. Cyclotron and Zeeman energy gaps are $\hbar\omega_c$ and $E_Z$, respectively. Shading illustrates the lowest spin-resolved Landau level contribution. Schematics are not to scale.

Fig. 3. Zero-field capacitance and extraction of quantum capacitance at $T = 4.2$ K. (a) Measured capacitance as a function of $V_{FG}$ for $V_{BG}$ = -60, 60, and 100 V. (b) Solid lines: measured traces for $V_{BG}$ = 60 and 100 V after subtracting constant offsets $C_p$ = 5.3 and 6.1 pF, respectively; symbols: least-squares fits using the phenomenological model $C_{model}$. The inset illustrates capacitive coupling to electrons near the BOX interface. (c) Quantum capacitance extracted using the series-capacitance relation and the fitted quadratic background. The background and sigmoid quantum-capacitance model were fitted simultaneously, with the lower plateau fixed at $C_{Q1} = e^2LWm_t/(p\hbar^2) = 10.17$ nF. Horizontal lines indicate $C_{Q1}$ and $2C_{Q1}$. The inset illustrates lower- and upper-valley contributions.

Fig. 4. Zero-field capacitance spectroscopy at $T = 4.2$ K. (a) Color map of $\partial^2C_{exp}/\partial V_{FG}^2$ versus $V_{FG}$ and $V_{BG}$. A and B mark the assigned lower- and upper-valley occupation onsets, respectively. Schematics illustrate electron localization near the FOX and BOX interfaces. (b) Capacitance and its first and second derivatives at $V_{BG} = 60$ V, shown from bottom to top. Arrows mark A and B. (c) Valley splitting estimated from the $V_{FG}$ separation between A and B using the geometric capacitance for BOX-interface electrons and the spin-degenerate, single-valley density of states. The 100 V point uses A and B from Fig. 3(a), identified by the same criteria.

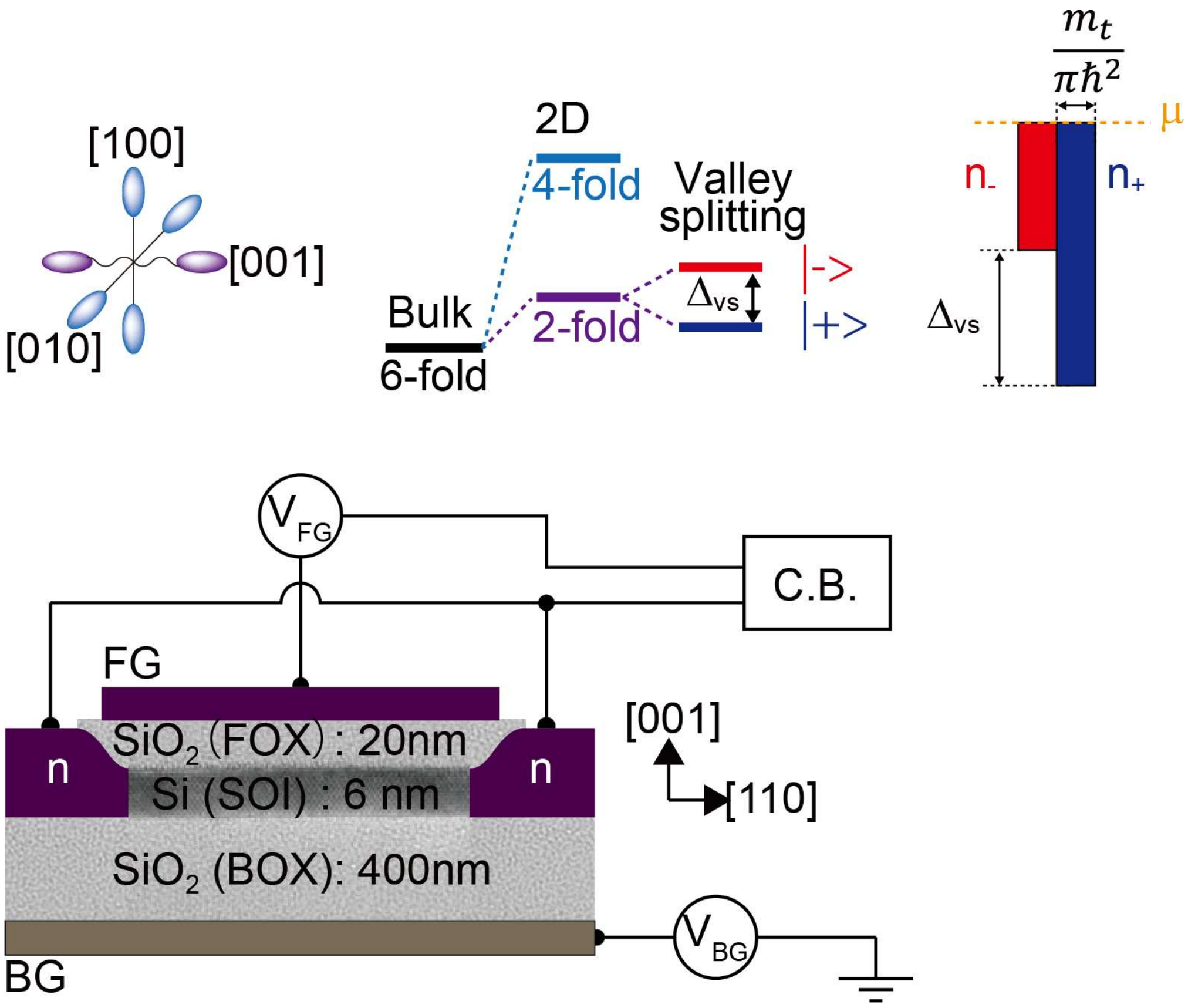

Fig.1 Device structure

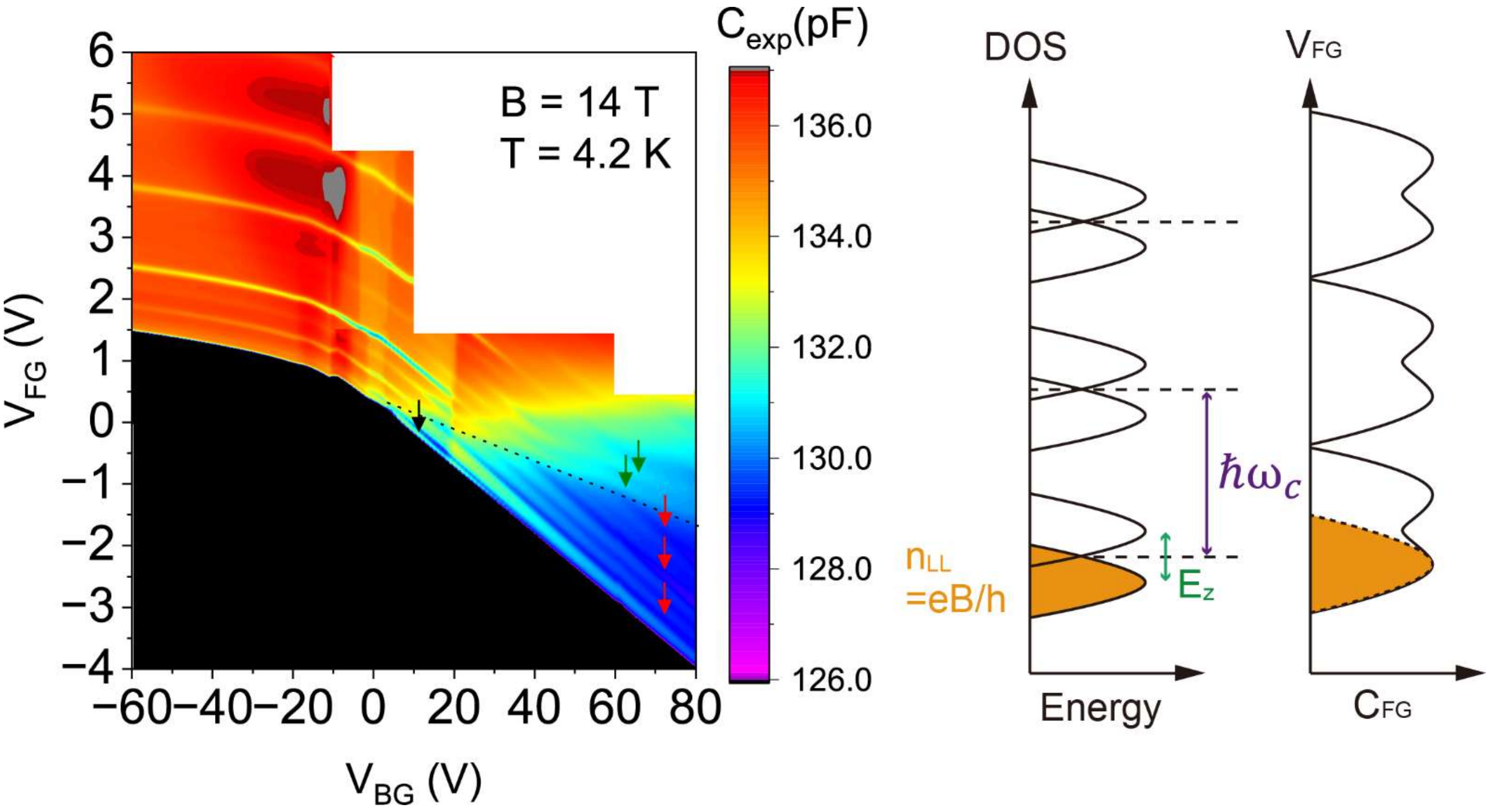

Fig.2 Magnetocapacitance spectroscopy

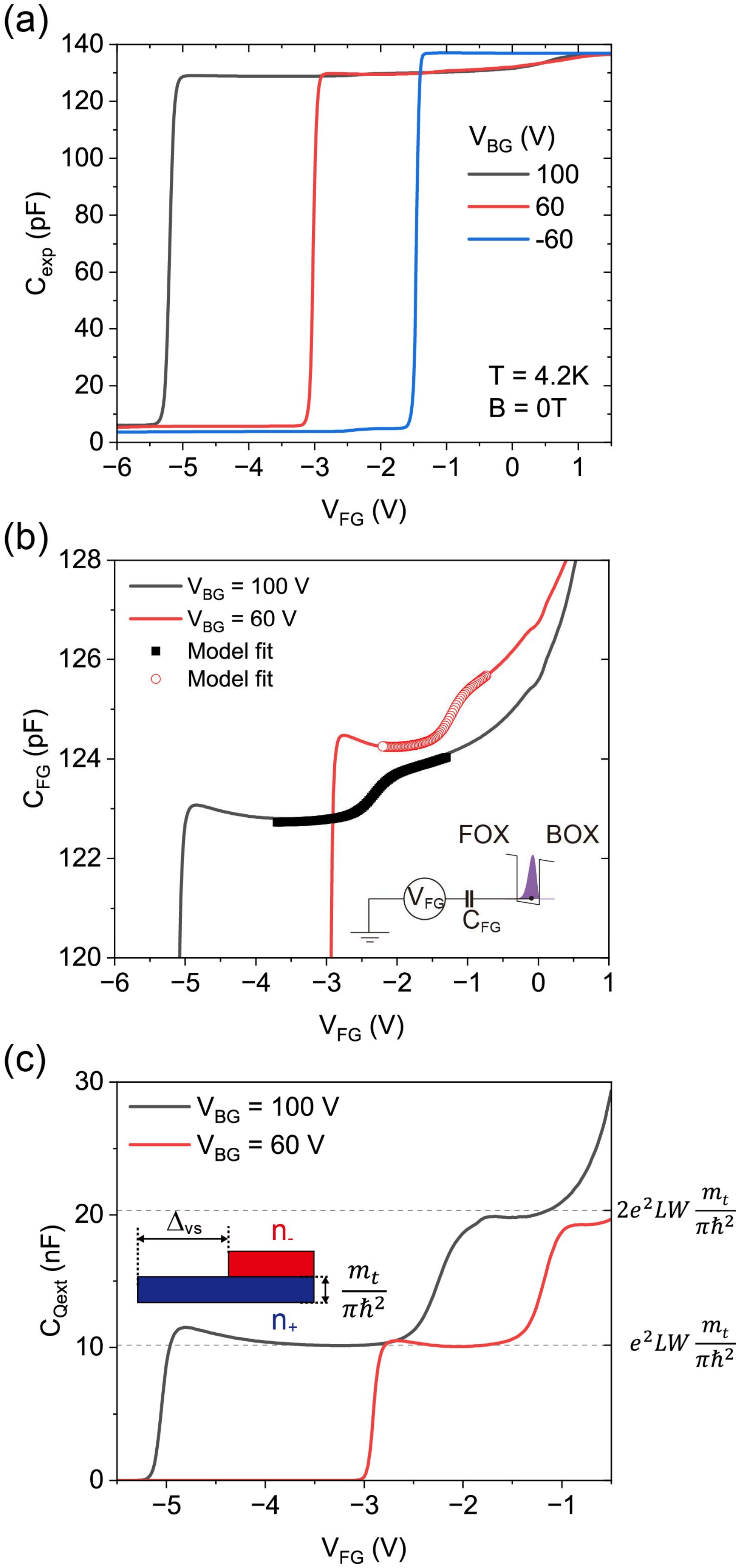

Fig.3 CV measurements

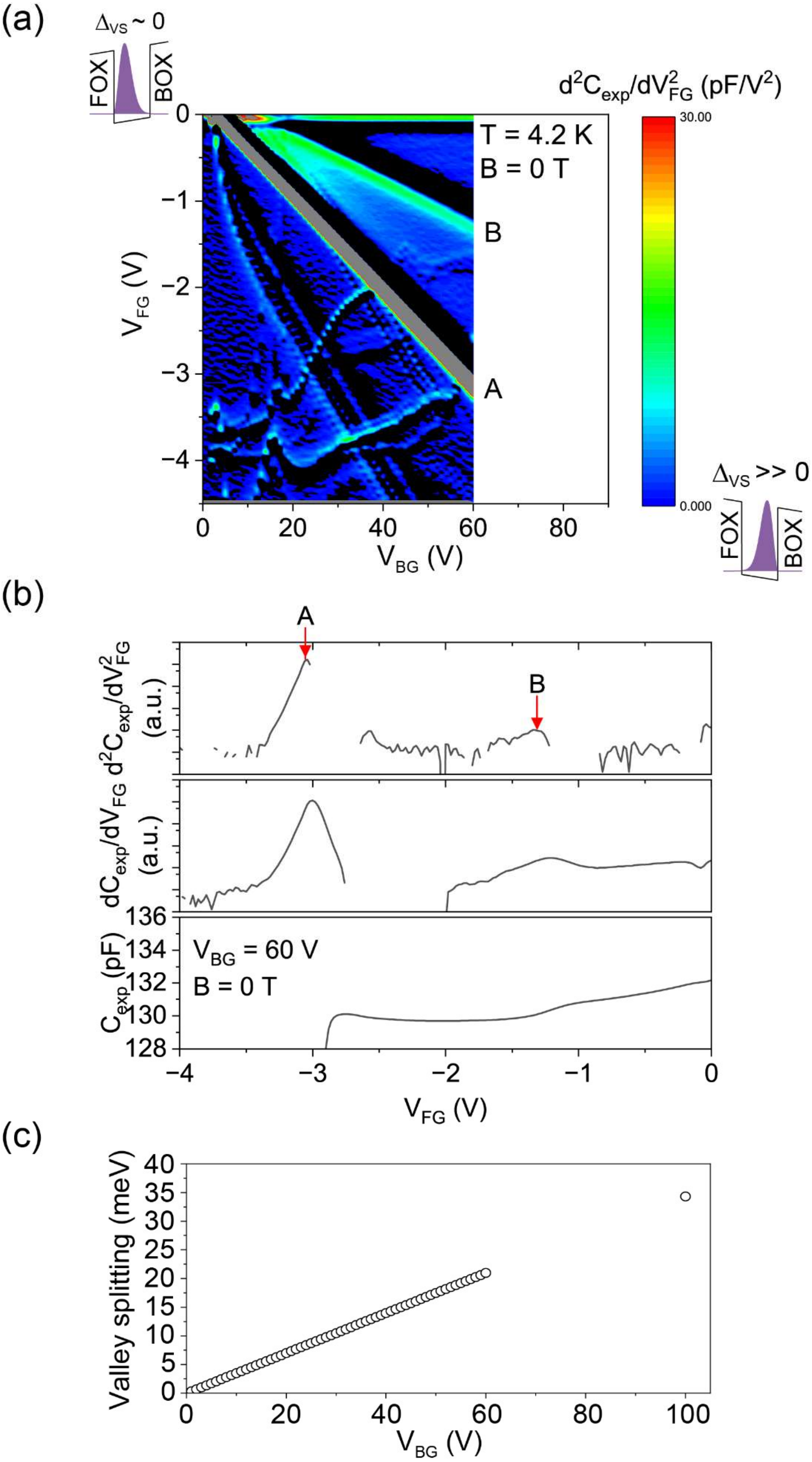

Fig. 4 Capacitance spectroscopy